%% file: main.tex
\documentclass[sigconf]{acmart}

\newcommand{\participantquote}[2]{\begin{quote}\small #2\unskip\nobreak\hfill\penalty50\hskip.4em\null\nobreak\hfill\textnormal{(#1)}{\parfillskip=0pt \finalhyphendemerits=0 \par}\end{quote}}
\newcommand{\rcell}{\raggedright\let\\\tabularnewline}

\setcopyright{cc}
\setcctype{by}
\copyrightyear{2027}
\acmYear{2027}
\acmDOI{10.1145/3833868.3874414}
\acmISBN{979-8-4007-2893-8/2027/03}
\acmConference[HRI '27]{Proceedings of the 2027 ACM/IEEE International Conference on Human-Robot Interaction}{March 08--12, 2027}{Santa Clara, CA, USA}
\acmBooktitle{Proceedings of the 2027 ACM/IEEE International Conference on Human-Robot Interaction (HRI '27), March 08--12, 2027, Santa Clara, CA, USA}
\hypersetup{pdflang={en-US},pdfauthor={Michael Joseph Sack, Lili Mkrtchyan, Hee Rin Lee, Malte F. Jung, Angelique Taylor}}

\begin{document}
\title{Beyond the Bedside}
\subtitle{Task Boundaries and Readiness Work in Hospital Robotics}
\input{authors}

\begin{abstract}
\input{sections/00_abstract}
\end{abstract}



\input{figures/teaser}

\maketitle
\hypersetup{pdftitle={Beyond the Bedside: Task Boundaries and Readiness Work in Hospital Robotics}}

\input{sections/01_introduction}
\input{sections/02_related_work}

\input{sections/03_methods}
\input{sections/04_findings}
\input{sections/05_discussion}
\input{sections/06_limitations}
\input{sections/07_conclusion}

\begin{acks}
We thank the hosting hospitals and staff across clinical units, pharmacy, and equipment operations who shared their work. We also thank Drs.~Jonathan St.~George, Kevin Ching, Alexander Fortenko, and Junaid Razzak, along with Kevin Fougere, for connecting us with hospital workers, and Huajie Cao for his contributions to our team's earlier studies. This work was supported by Office of Naval Research award N00014-19-1-2299 and National Science Foundation awards 2504533 and 2423127.
\end{acks}

\clearpage
\apptocmd{\thebibliography}{\widowpenalty=10000\brokenpenalty=100}{}{}
\bibliographystyle{ACM-Reference-Format}
\balance
\bibliography{references}
\end{document}

%% file: authors.tex
\author{Michael Joseph Sack}
\orcid{0009-0002-6012-1894}
\affiliation{%
  \institution{Cornell University}
  \city{Ithaca}
  \state{NY}
  \country{USA}}
\email{mjs596@cornell.edu}

\author{Lili Mkrtchyan}
\orcid{0009-0007-1105-8960}
\affiliation{%
  \institution{Cornell University}
  \city{Ithaca}
  \state{NY}
  \country{USA}}
\email{lm688@cornell.edu}

\author{Hee Rin Lee}
\orcid{0000-0002-5097-7309}
\affiliation{%
  \institution{Michigan State University}
  \city{East Lansing}
  \state{MI}
  \country{USA}}
\email{heerin@msu.edu}

\author{Malte F. Jung}
\orcid{0000-0001-9359-7122}
\affiliation{%
  \institution{Cornell University}
  \city{Ithaca}
  \state{NY}
  \country{USA}}
\email{mfj28@cornell.edu}

\author{Angelique Taylor}
\orcid{0000-0003-1285-6431}
\affiliation{%
  \institution{Cornell Tech}
  \city{New York City}
  \state{NY}
  \country{USA}}
\email{amt298@cornell.edu}

\renewcommand{\shortauthors}{Sack et al.}

%% file: sections/00_abstract.tex
Medical crash carts become prominent during emergency care, but their availability depends on work before and after bedside use. HRI studies of clinical teamwork, workplace integration, and robot maintenance establish the importance of supporting labor, largely around robots in use. We argue that a robot's task boundary tends to become the boundary of the system built around it, while the work that keeps the resource available crosses that boundary. Drawing on observations, informal conversations, and recorded interviews across two hospitals in one academic health system, we examine this work before the cart becomes robotic. We call it \emph{readiness work}: the off-task work that keeps a cart available for its next use. ``Off-task'' is relative to the cart's bedside task; for the workers who clean and restock, this is the job. We distinguish unit availability from restoration of a particular cart, component preparation from whole-cart readiness, and inventory records from patient documentation; medication removal does not establish administration. A cart that moves, senses, and reports would become one more participant in this work. We contribute an empirical account of readiness work and design questions about a robotic cart's departure, preparation, and record-making. Beyond whether the cart completes its bedside task, evaluation should ask which work automation removes, retains, or reassigns across roles.

%% file: figures/teaser.tex
\begin{teaserfigure}
\centering
\includegraphics[alt={Panoramic fieldwork photograph of multiple red crash carts staged in the equipment room at NewYork-Presbyterian Weill Cornell Medical Center. Five slate-navy callouts mark attached equipment (a green oxygen cylinder between carts on the left), the tracking form resting atop the center cart, its earliest-expiration label (EXP:10/11/25), the medication drawers (MEDS #1 and #2), and the teal closure seal on the lower right of the cart.},width=\textwidth]{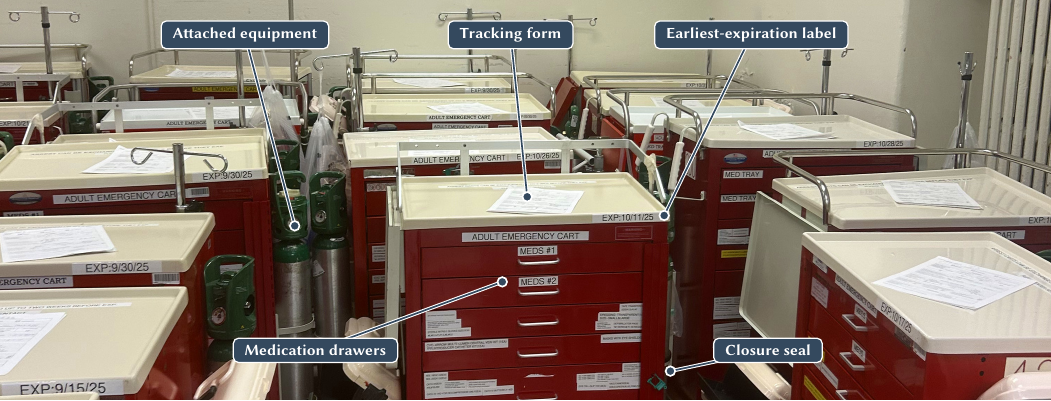}
\caption{Carts staged after resupply at NewYork-Presbyterian Weill Cornell Medical Center. Callouts mark forms, expiration labels, medication drawers, seals, and attached equipment linking clinical use to pharmacy and equipment operations.}
\Description{Panoramic fieldwork photograph of multiple red crash carts staged in the equipment room at NewYork-Presbyterian Weill Cornell Medical Center. Five slate-navy callouts mark attached equipment (a green oxygen cylinder between carts on the left), the tracking form resting atop the center cart, its earliest-expiration label (EXP:10/11/25), the medication drawers (MEDS #1 and #2), and the teal closure seal on the lower right of the cart.}
\label{fig:teaser}
\end{teaserfigure}

%% file: sections/01_introduction.tex
\section{Introduction}
\label{sec:intro}

Robots enter workplaces to perform recognizable tasks, and HRI field studies largely follow them there: into hospital delivery~\cite{Mutlu2008Organizations}, office life~\cite{Lee2012Ripple}, robotic surgery~\cite{Cheatle2019Sensing,Vermeulen2026Choreography}, assisted feeding~\cite{nanavati2023design}, and public streets~\cite{pelikan2024encountering}. These studies widen who counts as a participant, but each begins from the robot in use. We argue that a robot's task boundary tends to become the boundary of the system built around it, while the work that keeps the resource available crosses that boundary.

What lies past that boundary is a long-standing CSCW concern: how interdependent contributions are articulated and whose work is recognized~\cite{Schmidt1992Articulation,Star1999Layers}. We therefore bridge HRI with CSCW research on human--robot collaboration~\cite{johansen2024cscwhrc}. HRI has begun to study added labor around hospital and surgical robots and in workplace automation~\cite{Tornbjerg2021Hospital,Lee2025StopGap,Vermeulen2026Choreography,wang2026exploring}, and the care and repair that sustain consumer robots~\cite{kamino2025robot,kamino2026kept}. Unlike these studies of robots already in use, we document the labor a robot would enter before it exists, so we can ask what it would remove, retain, or reassign.

Our case is the medical crash cart, which holds medications and equipment for emergency care (Figure~\ref{fig:teaser}). Bedside use is the cart's briefest and most studied moment; the work that makes it possible spans more roles, places, and occasions. We distinguish the cart's \emph{on-task} use at the bedside from the \emph{off-task} work around it. This is a designer's distinction about the cart, and later the robot, not a judgment of workers' value or attention: cleaning and restocking are core duties for those who perform them, and for them a cart standing ready is already doing its job. We therefore call the off-task work that keeps the cart available for its next use \emph{readiness work}. Much of this work is visible to those who perform it but less so from the bedside, where design has centered.

Our prior work on robotic crash carts~\cite{Taylor2019Coordinating,Taylor2024Collaborative,Taylor2025Rapidly,Cao2026Training} studied the robot during resuscitation and training, taking a stocked, sealed cart as its starting condition. This study examines the work that produces that condition, and qualifies it in three ways. First, the supplies and documentation those designs treat as inputs~\cite{Taylor2019Coordinating,Taylor2024Collaborative,Taylor2025Rapidly} are produced by pharmacy staff, equipment personnel, coordinators, and record reviewers across units (\S\ref{circulation}). Second, because unit availability, cart restoration, and tray preparation are completed at different points, a cart that reports only its own movements can misreport its readiness (Table~\ref{tab:design}). Third, inventory records and patient documentation answer different questions (\S\ref{accounting}), limiting what a sensing cart can reliably report.

Drawing on fieldwork across two hospitals in one academic health system, we ask: \textbf{How do workers sustain crash-cart readiness beyond bedside use, and what should roboticists account for in that work?}

We make three contributions: (1)~an empirical account of the readiness work that sustains crash carts beyond bedside use, across roles and sites; (2)~grounded in that account, the argument that sustaining work crosses the task boundary around which robotic systems tend to be built; and (3)~design comparisons and evaluation questions for what a cart that moves, senses, and reports would remove, retain, or reassign (Table~\ref{tab:design}).

%% file: sections/02_related_work.tex
\section{Related Work}
\label{sec:related}

\subsection{Invisible work and readiness work}
No labor is inherently visible or invisible; visibility and recognition are shaped through workplace relations~\cite{Star1999Layers}. Background work that sustains institutionally recognized outcomes can be formally specified and skilled even when others encounter only its results~\cite{Star1999Layers}, and articulation work fits interdependent contributions together~\cite{Schmidt1992Articulation}. Making such work visible to managers or designers does not necessarily increase workers' influence: representations can also constrain how their work is understood and organized~\cite{Suchman1995Visible,Suchman2002Accountabilities}. Invisible work thus concerns recognition: whose expertise is valued, whose account informs design, and who has a say in changing the work.

Readiness work asks a different question of the same labor: what it accomplishes. Much of the work we report is formally specified, documented, and central to its performers' roles. It is visible to them and to those who review its records, yet overlooked by bedside-centered design, so invisible work alone is too narrow a frame for it. Readiness work names what this labor is for, keeping the cart available for its next use, and lets us ask where and by whom that availability is reached. The two concepts are complementary. Readiness work identifies what a robotic cart would enter; invisible work asks how that labor is recognized and who has a say when it changes, as HRI studies of stop-gap labor and worker participation in automation decisions also ask~\cite{Lee2025StopGap,wang2026exploring}.

\input{tables/coverage}
\input{figures/process_map}

\subsection{Beyond the ``on-task'' boundary}
When designers draw a boundary around a robot's primary task, that boundary tends to define the entire system built around it. Studying a robot in use is valuable; the risk arises when the people and activities present in that moment come to define whom the system is designed for. Hospital sociology has long counted the tending of equipment as part of medical work~\cite{strauss1985social}, and maintenance and repair studies show how the work that sustains technical systems is overlooked~\cite{Graham2007Order}.

Studies of deployed robots show work crossing this boundary. On public streets, Pelikan et al.~\cite{pelikan2024encountering} describe the accommodation work of people who encounter delivery robots while pursuing their own activities, and Reeves et al.~\cite{reeves2025opening} show that such encounters are asymmetric: passers-by do much of the work that makes them look like collaboration. In the operating room, Vermeulen et al.'s ethnography of Mako joint replacement~\cite{Vermeulen2026Choreography} describes a multi-actor choreography rather than a surgeon--robot dyad: nurses and robotic specialists maintain flow, and responsibility shifts among actors across the phases of an operation. Human factors research concurs: robotic surgery can reduce the surgeon's workload while increasing that of other team members~\cite{catchpole2019wild}, and its implementation has focused on surgeons' console skills more than on other team members, workspace, or organizational change~\cite{catchpole2024hfi}. Studying hospital courier robots, Tornbjerg Eriksen and colleagues find that teamwork depends on clear responsibility for the robots, prompt troubleshooting, and a suitable environment~\cite{Tornbjerg2021Hospital,eriksen2023teamwork}, and that deployment generates work unrecognized in stakeholders' ideas of how a robot should operate~\cite{krummheuer2025invisible}. Dolezal et al.\ argue that task-based approaches to robot design can overlook the conditions that underpin care~\cite{dolezal2026presence}.

These studies widen the system around a robot, but the work they document sustains the robot or its task. Our case concerns the resource a robot would carry, which already exists and is already sustained. Crash-cart design follows the same boundary: ergonomic redesigns target retrieval during a code (a resuscitation event)~\cite{rousek2011codecart,milloy2018crashcart}, while checking and restocking appear mainly in nursing and pharmacy studies~\cite{smith2008restocking,sin2022crashcart}. Our prior work likewise established supplies, teamwork, documentation, and training as design concerns at the bedside~\cite{Taylor2019Coordinating,Taylor2024Collaborative,Taylor2025Rapidly,Cao2026Training}, while pharmacy staff, equipment personnel, coordinators, and record reviewers sustain the cart beyond it. Readiness work is what they accomplish on the off-task side of that boundary.

%% file: tables/coverage.tex
\begin{table*}[t]
\caption{Fieldwork and analyzed materials (left) and recorded speakers (right). Activities overlap within the 14 visits. P1--P4 identify only the speakers quoted in \S\ref{sec:findings}; session labels S1--S3 are identifiers only.}
\label{tab:coverage}
\small
\begin{tabular}[t]{@{}p{2.25cm} p{\dimexpr .62\textwidth-2.25cm-2\tabcolsep\relax}@{}}
\toprule
\rcell\textbf{Activity} & \rcell\textbf{Coverage and materials}\\
\midrule
\rcell Settings & \rcell H1: emergency department (ED), medical and cardiac intensive care units (MICU, CICU), step-down unit, pharmacy, equipment operations. H2: ICU rounds, simulation.\\
\addlinespace
\rcell Observation and walkthroughs & \rcell Three researchers; 14 visits, approx.\ 90 hours over six months; end-to-end and targeted walkthroughs. Four composite fieldnote documents; informal comments attributed by role and setting.\\
\addlinespace
\rcell Interviews & \rcell Three recorded interviews with four speakers (right); three transcripts.\\
\addlinespace
\rcell Mock code (H2) & \rcell One session of two 5--10-minute scenarios with 10--15-minute debriefs, in fieldnotes. Simulation; no live resuscitation.\\
\addlinespace
\rcell Photographs and documents & \rcell About 200 images of artifacts and infrastructure (same-artifact views are not independent episodes); written procedures, forms, posted instructions, and staff correspondence.\\
\bottomrule
\end{tabular}\hfill
\begin{tabular}[t]{@{}l p{2.1cm} l l@{}}
\toprule
\textbf{ID} & \rcell\textbf{Role} & \textbf{Site, unit} & \textbf{Session}\\
\midrule
P1 & \rcell Pharmacist & H1 ED & S1, individual\\
\addlinespace
P2 & \rcell ED team member & H1 ED & S2, individual\\
\addlinespace
P3 & \rcell Nurse leader & H1 MICU & S3, joint\\
\addlinespace
P4 & \rcell Clinical manager & H1 MICU & S3, joint\\
\bottomrule
\end{tabular}
\end{table*}

%% file: figures/process_map.tex
\begin{figure*}[t]
\centering
\includegraphics[width=\textwidth,alt={Four panels are joined left to right by arrows. Field engagement covers end-to-end and focused walkthroughs, recorded interviews and informal accounts, a mock code with feedback, and photographs and documents. Organizing materials covers field journals and three transcripts, transcription by hand checked by a second researcher, and images and written accounts. Comparative analysis covers descriptive coding that retains source status, workflow and document maps, and alternative explanations and counterexamples. Findings and inquiry covers readiness work as renewal, circulation, and accountable preparation; the inventory-clinical distinction; and design questions and future evaluation. A dashed arrow returns from comparative analysis to field engagement, labeled returning to sources when an explanation did not fit.}]{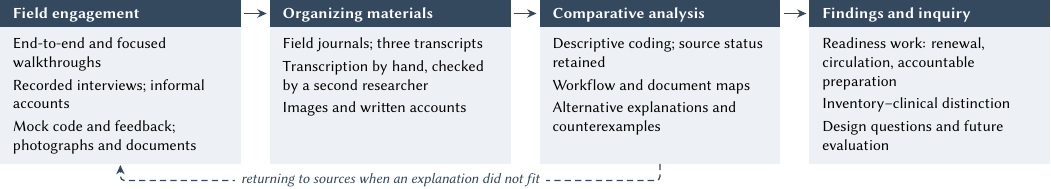}
\caption{Study overview. Collection, material organization, and analysis overlap.}
\Description{Four panels are joined left to right by arrows. Field engagement covers end-to-end and focused walkthroughs, recorded interviews and informal accounts, a mock code with feedback, and photographs and documents. Organizing materials covers field journals and three transcripts, transcription by hand checked by a second researcher, and images and written accounts. Comparative analysis covers descriptive coding that retains source status, workflow and document maps, and alternative explanations and counterexamples. Findings and inquiry covers readiness work as renewal, circulation, and accountable preparation; the inventory-clinical distinction; and design questions and future evaluation. A dashed arrow returns from comparative analysis to field engagement, labeled returning to sources when an explanation did not fit.}
\label{fig:process_map}
\end{figure*}

%% file: sections/03_methods.tex
\section{Methods}
\label{sec:methods}

\subsection{Setting, field engagement, and ethics}
\label{setting-and-field-engagement}
We conducted a qualitative field study of crash-cart work at two hospitals in one academic health system: NewYork-Presbyterian Weill Cornell Medical Center (\emph{H1}) and NewYork-Presbyterian Lower Manhattan Hospital (\emph{H2}). Three researchers made 14 visits, about 90 hours on site, over six months (Table~\ref{tab:coverage}, Figure~\ref{fig:process_map}). H1, the primary site, was selected through our research group's long-standing relationship with it from prior studies; H2 was added when one of our clinical hosts offered a visit there. H1 connected clinical-unit accounts with pharmacy and equipment operations; H2 added intensive care unit (ICU) rounds and a mock-code exercise with feedback. We do not treat them as a matched comparison.

Guided by an orienting question set before fieldwork (\S\ref{analysis}), end-to-end walkthroughs and targeted visits followed carts through requests, movement, tray handling, cleaning, replenishment, verification, reassembly, and return.

\emph{Ethics.} The study was approved by Cornell University's Institutional Review Board (protocol IRB0145631, ``Intelligent Systems That Support Healthcare Teams''). Interviewees gave written informed consent, including to audio recording, and could withdraw at any time; staff we observed or spoke with informally, including mock-code participants, were informed of the study and could decline. Patients were not participants, we recorded no patient information, and photographs show only artifacts and infrastructure.

\emph{Positionality.} We are HRI researchers with backgrounds in ethnography, design, robotics, and cognitive science; none of us is a clinician, though one of us holds a faculty appointment in emergency medicine. We were not newcomers to the topic: each of us co-authored prior robotic crash-cart studies that this work extends~\cite{Taylor2019Coordinating,Taylor2024Collaborative,Taylor2025Rapidly,Cao2026Training}, conducted partly at H1, and we arrived disposed to see the cart from the bedside. This study turns to what that focus left out.

\subsection{Data collection}
\label{study-materials}
Participants were recruited on site through snowball sampling. Fieldnotes were handwritten, supplemented by digital notes and audio memos. Interview audio was transcribed by hand and checked for accuracy by a second researcher. P1--P4 are the four speakers in the three recorded sessions, all at H1; other staff, including those at H2, are paraphrased by role and setting. We keep observed activity, demonstrations, reported routines, and simulation feedback distinct: an explanation during a walkthrough is not a witnessed action.

\subsection{Analysis}
\label{analysis}
We analyzed the work surrounding crash carts beyond bedside use through abductive thematic analysis~\cite{Timmermans2012Abduction}. Abduction fit because we entered the field with sensitizing concepts and an orienting question but no coding frame, and because it treats observations that existing concepts fail to explain as the occasion for new framing. The concepts were articulation work and invisible work~\cite{Schmidt1992Articulation,Star1999Layers,Suchman2002Accountabilities}. The question asked \emph{what the crash cart's lifecycle comprises and who takes part in it}. We chose both to keep less-recognized labor and its power relations in view, as a check on our bedside-centered disposition as HRI researchers. In early walkthroughs the question gave us a working contrast between bedside use and everything else, which set the study's scope but was not yet a named concept.

During analysis, invisible work alone proved too narrow. Much of what we observed was formally specified, visible, and central to its performers' roles, yet overlooked by bedside-centered design. \emph{Readiness work} emerged to name what this labor accomplishes, keeping the cart available, and the distinct points at which availability is reached. The orienting question narrowed with it, from what the lifecycle comprises to how workers sustain readiness beyond bedside use (\S\ref{sec:intro}). We adopted the on-/off-task wording in writing up, to name the boundary this work crosses.

The first author was the primary coder; other researchers examined and refined the interpretations without coding in duplicate, so we report no inter-rater agreement. Descriptive codes recorded what prompted an activity, the roles involved, the objects and records handled, and dependencies on later work. We compared accounts within and across roles and settings, returning to sources when a provisional explanation did not fit a contrasting account. Analytic memos record two such revisions: accounts of opening additional carts qualified an interpretation of uniform restraint (\S\ref{reserve}), and recognition of stocking responsibility complicated an equation of limited procedural knowledge with devaluation (\S\ref{accounting}).

Workflow mapping~\cite{Langley1999Process} traced cart bodies, medication trays, unit availability, and records separately instead of on one timeline. Document and photograph comparisons~\cite{Prior2008Documents,Bowen2009} separated a form's printed requirements, its completed entries, and the activity around it.

%% file: sections/04_findings.tex
\section{Findings}
\label{sec:findings}

Three connected themes organize our account of readiness work across clinical and operational settings: renewing an emergency reserve, maintaining availability through circulation, and making preparation and use accountable. Each closes by interpreting a tension in readiness work: authority, familiarity, and trust.

\subsection{Renewing an emergency reserve}
\label{reserve}
\input{figures/lock_seal}
\subsubsection{Renewal without consumption.}
\emph{Renewal} replaces a cart's contents as they are used or approach expiration. H1 MICU accounts describe replenishing carts as expiration approaches, including when contents have not been used. Equipment Center accounts likewise distinguish use-triggered replenishment from expiration-related work. A photographed cart-rail instruction permits exchange before expiration.

Seals introduce another trigger. MICU fieldnotes describe accidental contact breaking a seal and initiating replenishment without reported consumption. The seal and expiration label in Figure~\ref{fig:seal} are visible readiness markers whose meaning depends on the cart's history and configuration. P2 described recording lock numbers and checking a missing lock even when trays remained sealed. Asked whether cart types differed by department, P2 explained:
\participantquote{P2}{The same department can have different types. The standard is the same, but the physical carts vary. The ED team has nothing to do with which cart type they get---it's just a one-for-one swap.}
The same interview describes a purple post-use marker that was not always applied. A missing lock therefore calls for interpretation of the cart's configuration, marking practice, and possible use.

\input{figures/readiness_map}
\subsubsection{Access decisions anticipate later obligations.}
Asked about obtaining medication without opening the cart, P1 connected the clinical situation to later replenishment:
\participantquote{P1}{Yes, sometimes. If it's not a cardiac arrest and you only need one medication, we'll sometimes just grab it from the pharmacy, because opening a crash cart and then having to replace the whole thing is very labor-intensive. We don't have to open them unless absolutely necessary.}
H2 notes similarly connect opening with the work of several people. In the MICU interview, P4 described alternative unit stocks. Asked whether every emergency required opening a cart, P3 explained:
\participantquote{P3}{It depends. Some things don't require everything that's in the cart. I've seen us just have it nearby. [\ldots] I've seen other units---maybe med-surg units or step-down---call a rapid, which is not a code, and not crack it open because they're able to pull the medication from elsewhere since it's more organized. I've seen it both ways. It's not that common to not open it, though.}
P4 also described occasions requiring another cart when particular drugs ran out. Cardiac- and medical-ICU notes describe additional openings, while H2 accounts distinguish item depletion from exhausting the available carts.

In these accounts, opening a cart is a bedside judgment made case by case, and the additional openings show that restraint varies. Its consequences fall elsewhere: opening a cart, or breaking its seal, can commit others to replenishing it. Authority over the reserve is exercised by those who use it, while its costs are often absorbed by those who keep it ready. Readiness work thus crosses the on-/off-task line before any exchange begins: anticipated replenishment shapes whether staff open a cart at the bedside.

\subsection{Maintaining availability through circulation}
\label{circulation}
\subsubsection{Different resources have different trajectories.}
P2 called replacing a used cart a waterfall exchange:
\participantquote{P2}{We do a ``waterfall exchange''---we get a full new cart and bring it back to the location where the used one came from.}
Restoring unit access is therefore different from \emph{restoration}: returning the removed cart itself to service. Staged carts with forms and labels (Figure~\ref{fig:teaser}) show the prepared stock supporting this exchange.

The role-based overview in Figure~\ref{fig:readiness_map} separates \emph{preparation}, physically readying a cart or tray for its next use, from the associated records. Trays can be prepared apart from bodies. P1 showed tagged trays and explained missing-item identification, replenishment, rescanning, and sealing, while explicitly stating that operational restocking was not their responsibility. When asked about running out of medication during care, P1 described component substitution and its limits:
\participantquote{P1}{Sometimes you do run out of a specific medication. [\ldots] Sometimes we'll just open a second cart and grab the whole tray, then swap out the trays. The one that got depleted gets swapped out by the unit coordinator. [\ldots] But I wouldn't anticipate a code needing more than two code trays. That would be an abnormally long resuscitation.}

Staff correspondence distinguishes Storeroom refilling from storage and swapping at a tray-exchange point. Open trays return there while the body goes to the Equipment Center. A cart later receives a replacement tray, which is locked into place before holding and dispatch at the Equipment Center. MICU notes describe coordinator-led wiping at the unit; Equipment Center notes describe aide-led decontamination, replenishment, and another inventory check. Oxygen tanks take a third route: a soiled utility room notice directs them to a stand in the clean supply room.

\subsubsection{Obtaining access and leaving evidence.}
Requests connect the contributions through different channels. P2 described verbal requests through coordinators and no website for the ED role's part of exchange. MICU accounts describe messaging equipment personnel through Sentact, and a CICU coordinator discussed Rover transport orders.\footnote{Sentact (a request and status system), Rover (a mobile application discussed in connection with Epic), and Epic (the electronic health record) are named as in field accounts; descriptions reflect local practice at the time of fieldwork.}

Asked about the time required, P2 linked the journey to whether staff were on hand:
\participantquote{P2}{It depends. When you go upstairs, if there's someone there on the spot, it's quick. If not, you have to call---there's a phone, and they'll say ``we'll be there in two minutes.'' To be safe, I would say it could be 15 minutes total. After you drop off the trays, that's it for your part.}
Asked whether the same cart had to be taken back, P2 described self-service collection:
\participantquote{P2}{No, you come in and get an exchange cart. There's a protocol: if there's no one here, you can self-grab a cart, but you have to be honest and fill out the form. They track the carts when they go.}
Available carts were kept apart from those being worked on. Collection still included checking the code-charts box, CPR board, Ambu bag, oxygen tank, and cart closure, attending to expiration, and recording origin, destination, name, date, and time. The entry, filed before departure, recorded the intended movement; subsequent arrival was outside its scope. Spatial organization, checks, and a record supported exchange without a counterpart attending every transition.

Such arrangements require local familiarity. Equipment Center notes describe new aides having difficulty locating stock. Familiarity is taught: step-down notes mention rapid-response support and an initial orientation, P4 described preceptors explaining drawer contents, and P3 cited formal orientation. MICU notes also describe carts borrowed for anticipated surges and left away from their home units. The resulting difference between assigned and current locations complicates tracking availability; any effect on the lending unit's supply remains unestablished.

Self-service exchange presumes staff who know where stock is kept, what to check, and what to record. New aides lack that familiarity at first, so readiness depends on who is on hand as well as what is stocked. Borrowing raises a question of authority these accounts do not settle: who may move a cart from its assigned unit, and who must then know where it is. Readiness work may also cross the on-/off-task line during care: on P1's account alone, a prepared tray can enter an ongoing code.

\subsection{Making preparation and use accountable}
\label{accounting}
\input{figures/record}
\subsubsection{A shared record connects distinct contributions.}
The blank cart tracking form (Figure~\ref{fig:record}) has five sections, which signpost this account. \emph{Cart intake} asks about cleanliness, rust, and whether drawers, locks, and casters work. \emph{Supply restocking} distinguishes first and second checks; \emph{pharmacy tray restocking} records tray identifiers and expiration dates; \emph{cart completion} is a checklist that includes expiration labeling, locks, and oxygen; \emph{distribution} follows. Fields name preparation roles, so the shared form retains the scope and attribution of these contributions.

A completed example links entries to material markers: the pharmacy-lock numbers match numbered seals, and the expiration date displayed at \emph{cart completion} matches the earliest of three recorded dates, here the supply expiration date. The form specifies this minimum-date rule and separately retains the two tray dates under \emph{pharmacy tray restocking}. Printed fields, entered marks, and performance of a check remain distinct evidence.

Past \emph{distribution}, photographs show wall pockets labeled for adult carts and unit-aide information, and a box for papers from carts removed from the center, indicating documentary organization beyond a cart's departure; their use as an archive, processing queue, or backlog remains open.

\subsubsection{Recognition differs from familiarity.}
Asked about replenishment scanning, P3 described the limits of their familiarity:
\participantquote{P3}{Oh, I don't know. I have no idea about the restocking process, to be honest. All I see is when the cart arrives. I don't know if the techs are scanning stuff inside it. I'm sure there's some type of process.}
This uncertainty coexisted with oversight through records. Earlier in the same joint interview, P4 described reviewing them:
\participantquote{P4}{From a regulatory perspective, I get all the sheets at the end of the month. We collect and file them and make sure they're all filled out properly. It's important to check the equipment each shift, that kind of thing---but it's very hands-off.}
P2 recognized the care that stocking involves:
\participantquote{P2}{It takes time because there's a lot of items, and you want to be very precise. When a doctor opens the cart during an emergency, you want to make sure what you listed is there. Everyone is going to be panicking, so they check expiration dates, quantities---it's a very critical position because you're taking big responsibility.}
Asked immediately afterward whether somebody checked that work, P2 answered:
\participantquote{P2}{I think they do an overview. I don't know if someone oversees that person specifically, but I think it's a trust system.}
P3 sought a retrievable electronic log and less paper handling; we did not verify whether paper is required. Asked whether oversight sheets also went into Epic, P3 distinguished their purpose:
\participantquote{P3}{No, no, no. This is separate. This is stuff for the Joint Commission or the Department of Health. It's not being registered anywhere in Epic. Epic is more patient-related---specific to the patient. This is related to regulatory purposes for the hospital, so it doesn't go into patient charts. That's why there's no Epic component.}

\subsubsection{Interpreting inventory events for clinical records.}
\label{sec:clinical-fact}
An H2 pharmacist explained that medication could be removed for ease of access without being administered. When the interviewer proposed automatic removal tracking, P4 similarly qualified what it would reveal:
\participantquote{P4}{I think it's a cost-savings thing. The other thing is, I don't know what the process of restocking is now, because sometimes the only drawer we open is the medication tray. Sometimes people grab stuff they don't necessarily need. There are things that, when you're done, you may throw them back in, but maybe you didn't actually pull them out to use. If you can create electronic tracking for that, it would be wonderful---beneficial to the organization for cost savings. You'd see what you pulled out, when you pulled it out. [\ldots]}
The proposed design elicited expectations of benefit; savings remain to be evaluated.

P1 demonstrated the nursing documentation interface and described delayed entry when asked whether events were recorded automatically:
\participantquote{P1}{It should. Sometimes nurses will just write it on paper and record it later, so it's not always used in real time. It depends on whatever works best for that person.}
P3 and P4 each described mobile capture followed by desktop completion, including unfinished entries. The mock-code notes illustrate a related dependence on communication: the recorder used a phone timer while the leader requested timing information; in feedback, uncertainty about administered medication prompted discussion of clearer communication and positioning. The notes leave the cause of that uncertainty unresolved. Documenting administration requires access to the clinical action, alongside any timing or item-movement information.

In these accounts, those who oversee or rely on a prepared cart do not witness its preparation: P3 meets the cart on arrival, P4 reviews completed sheets, and P2, in a single remark, calls oversight of stocking a ``trust system.'' This trust accompanies recognition of the stocker's responsibility and rests on records attributing each check. Readiness work therefore includes producing the grounds on which others accept a cart as ready. Work crosses the on-/off-task line again when clinical documentation outlasts the code, even as patient records stay separate from inventory logs. Across the findings, carts, components, unit access, and records have different completion points.

%% file: figures/lock_seal.tex
\begin{figure}[t]
\centering
\includegraphics[alt={Two side-by-side fieldwork photographs labeled a and b. Panel (a) shows a close-up of a teal breakaway seal attached through a red crash cart metal closure latch. Panel (b) shows the upper corner of a different red crash cart model displaying an earliest-expiration label (EXP:07/01/25) above a red warning plate and beside a white split two-bar plastic lock secured with a teal breakaway seal. Numeric identifiers on both seals are masked.},width=\columnwidth]{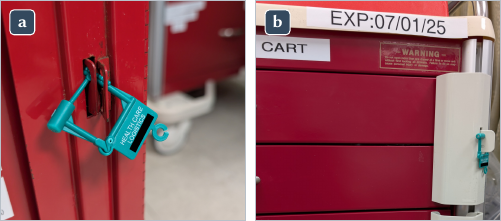}
\caption{Material readiness markers and cart variation. (a)~A breakaway seal on a metal latch; (b)~an earliest-expiration label beside a split two-bar lock on another cart model. Seal identifiers are masked.}
\Description{Two side-by-side fieldwork photographs labeled a and b. Panel (a) shows a close-up of a teal breakaway seal attached through a red crash cart metal closure latch. Panel (b) shows the upper corner of a different red crash cart model displaying an earliest-expiration label (EXP:07/01/25) above a red warning plate and beside a white split two-bar plastic lock secured with a teal breakaway seal. Numeric identifiers on both seals are masked.}
\label{fig:seal}
\end{figure}

%% file: figures/readiness_map.tex
\begin{figure*}[t]
\centering
\includegraphics[width=\textwidth,alt={Four role rows cross three columns: bedside use (on-task), then, past a dashed vertical line, readiness work (off-task, time running rightward) and records. In the clinical unit row, a cart opened in a code (the only bedside box) or near expiration or a broken seal triggers requesting or collecting a cart. On request, the unit coordinator makes the exchange: a prepared cart comes to the unit and the opened cart leaves, tagged unit access restored. The Equipment Center inspects the opened cart, decontaminates, restocks and rechecks non-medication supplies, installs a tray, locks, and holds, tagged cart restored; held carts supply later exchanges. In the pharmacy row, the open tray returns to a tray-exchange point, the Storeroom identifies gaps, refills, rescans, and seals, and the tray-exchange point stores and swaps trays, tagged tray prepared. Three numbered arrows cross the dashed line to or from the opened cart: 1, starting in the coordinator row at no box, anticipated replenishment shapes opening a cart; 2, from the held prepared cart, a second cart's prepared tray can enter an ongoing code; 3, out to clinical documentation, completed after the event. A heavy rule keeps this patient record apart from inventory records: a checkout entry for the exchange and one cart form spanning Equipment Center and pharmacy. Letters mark sensing at both triggers, cart inspection, and gap identification; self-movement at the exchange and checkout entry; reporting at the request, tray installation, the checkout entry, and the cart form.}]{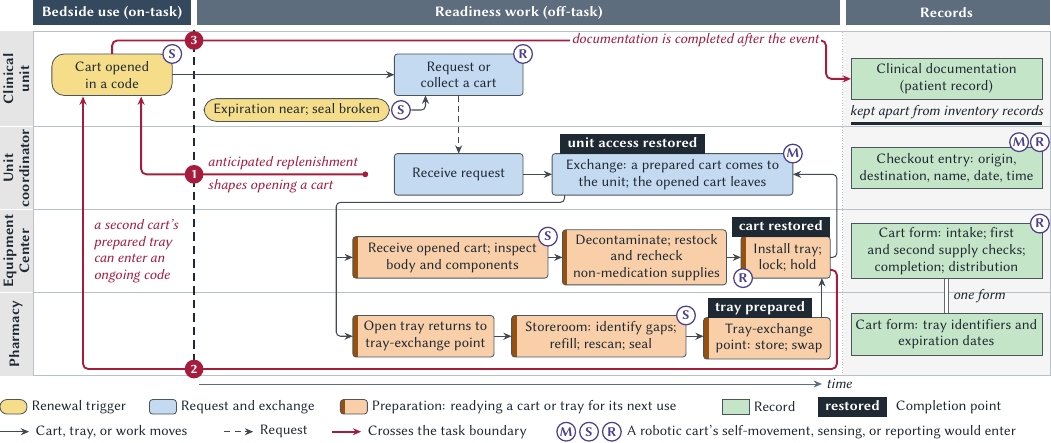}
\caption{Readiness work across roles and settings. Numbered arrows cross the bedside task boundary; tags mark where a unit, a cart, and a tray each become ready; letters mark where a robotic cart's capabilities would enter.}
\Description{Four role rows cross three columns: bedside use (on-task), then, past a dashed vertical line, readiness work (off-task, time running rightward) and records. In the clinical unit row, a cart opened in a code (the only bedside box) or near expiration or a broken seal triggers requesting or collecting a cart. On request, the unit coordinator makes the exchange: a prepared cart comes to the unit and the opened cart leaves, tagged unit access restored. The Equipment Center inspects the opened cart, decontaminates, restocks and rechecks non-medication supplies, installs a tray, locks, and holds, tagged cart restored; held carts supply later exchanges. In the pharmacy row, the open tray returns to a tray-exchange point, the Storeroom identifies gaps, refills, rescans, and seals, and the tray-exchange point stores and swaps trays, tagged tray prepared. Three numbered arrows cross the dashed line to or from the opened cart: 1, starting in the coordinator row at no box, anticipated replenishment shapes opening a cart; 2, from the held prepared cart, a second cart's prepared tray can enter an ongoing code; 3, out to clinical documentation, completed after the event. A heavy rule keeps this patient record apart from inventory records: a checkout entry for the exchange and one cart form spanning Equipment Center and pharmacy. Letters mark sensing at both triggers, cart inspection, and gap identification; self-movement at the exchange and checkout entry; reporting at the request, tray installation, the checkout entry, and the cart form.}
\label{fig:readiness_map}
\end{figure*}

%% file: figures/record.tex
\begin{figure}[t]
\centering
\includegraphics[alt={A blank form headed Crash Cart Number, with adult, pediatric, and neonatal categories. Five sections record cart intake, supply restocking with first and second checks, pharmacy-tray identifiers and expiration, a cart-completion checklist, and distribution. The completion checklist covers expiration labeling, medication trays, cleanliness, intact locks, oxygen, a CPR board, and an empty sharps container. All entry fields in this template are unfilled.},trim=34bp 34bp 34bp 34bp,clip,width=.96\columnwidth]{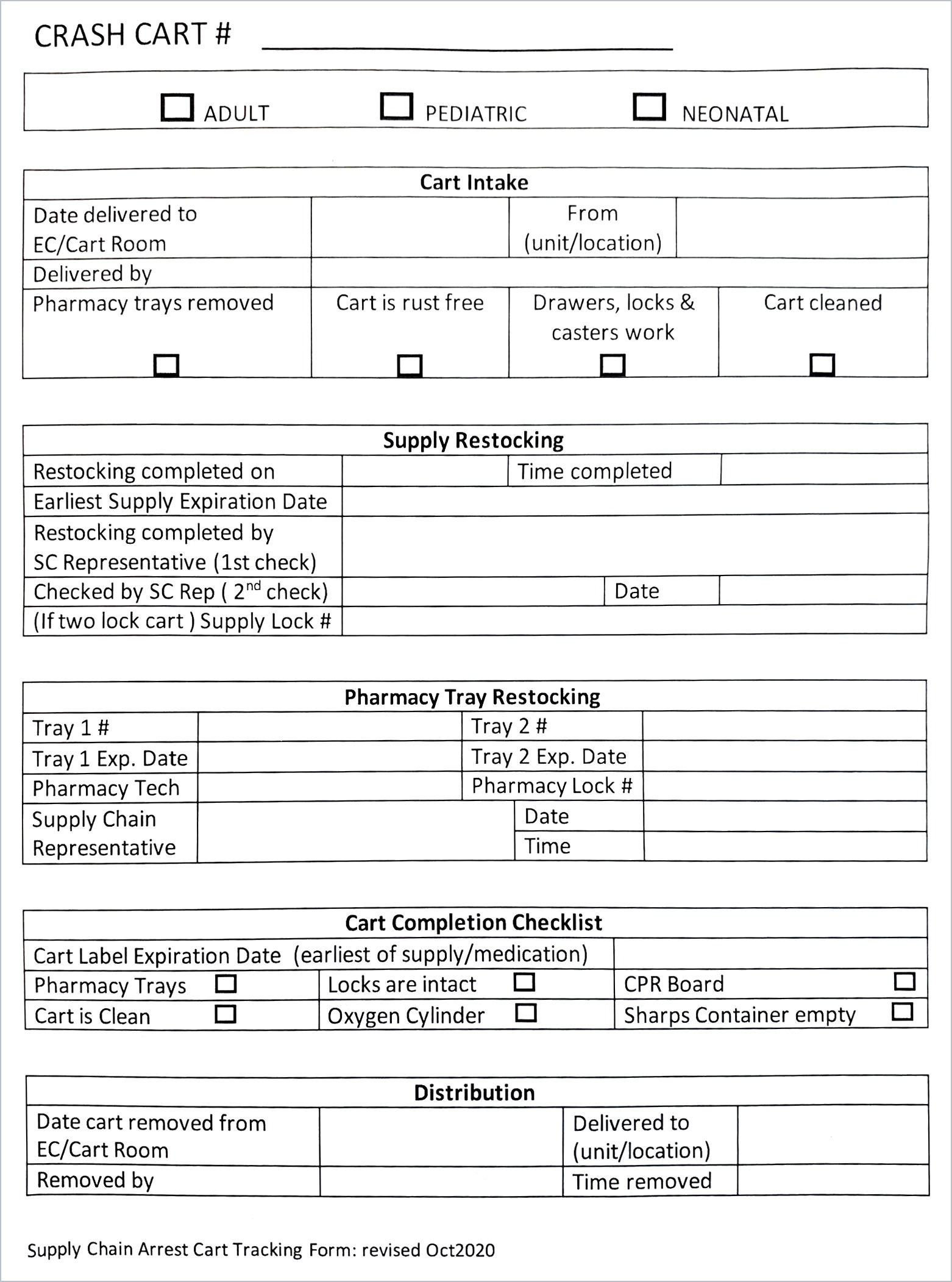}
\caption{Blank Supply Chain Arrest Cart Tracking Form. Its five sections connect cart intake, supply restocking, pharmacy tray restocking, cart completion, and distribution.}
\Description{A blank form headed Crash Cart Number, with adult, pediatric, and neonatal categories. Five sections record cart intake, supply restocking with first and second checks, pharmacy-tray identifiers and expiration, a cart-completion checklist, and distribution. The completion checklist covers expiration labeling, medication trays, cleanliness, intact locks, oxygen, a CPR board, and an empty sharps container. All entry fields in this template are unfilled.}
\label{fig:record}
\end{figure}

%% file: sections/05_discussion.tex
\section{Discussion}
\label{sec:discussion}

\input{tables/design}

\subsection{Readiness work crosses the task boundary}
\label{disc:boundary}
Design centered on a robot's immediate task tends to treat that task boundary as the boundary of the system itself. For a robotic crash cart that boundary would be drawn at the bedside, and the findings show work crossing it in both directions: anticipated replenishment shapes whether staff open a cart (\S\ref{reserve}); on one participant's account, a prepared tray can enter an ongoing code (\S\ref{circulation}); and the bedside's own documentation continues after the event (\S\ref{sec:clinical-fact}). Work crosses the line, but each kind of evidence keeps its scope: a removal leaves administration open, and inventory records and patient documentation answer different questions.

Our prior work scoped robotic crash-cart design around a cart arriving at the bedside already stocked, sealed, and verified. The findings qualify that starting condition in three ways: the stock and its records are other workers' products; a unit, a cart, and a tray become ready at different points, so a cart reporting its own journey could misreport readiness; and a sensed removal cannot stand in for a clinical entry. Around deployed hospital and surgical robots, responsibility shifts among actors within an operation~\cite{Vermeulen2026Choreography}, workload can shift from surgeons to other team members while implementation attends to the console~\cite{catchpole2019wild,catchpole2024hfi}, and courier robots depend on clear responsibility while generating unrecognized work~\cite{eriksen2023teamwork,krummheuer2025invisible}. Our case shows that such shifts can be anticipated before deployment: responsibility for the cart is already allocated through attributed checks, and a robot would enter that allocation. This work is specified and reviewed within the organization yet absent from the design frame; recognition at work does not secure it in design.

Within the hospital, the picture is mixed: participants respected stocking expertise and reviewed its records while knowing little of the upstream work. Star and Strauss~\cite{Star1999Layers} and Suchman~\cite{Suchman2002Accountabilities} direct attention to which representation serves whom. Workers need influence over what is automated, what counts as evidence, and how claims are corrected, connecting to Wang et al.'s emphasis on participation in automation decisions~\cite{wang2026exploring} and motivating participatory development as a next step.

Four lessons follow for robots that move or sense shared resources. (a)~Who draws the task boundary shapes whose labor counts. Here, bedside staff decide whether to open a cart while others often absorb its replenishment, who may borrow one is unsettled, and a stocker's account is accepted through attributed records (\S\ref{reserve}--\ref{accounting}). A robot defined by the bedside task would build in that asymmetry; following the resource's lifecycle instead of the robot's task counters it, though hierarchies such as nurse--physician roles during codes~\cite{Taylor2019Coordinating} are specific to this setting. (b)~``Ready'' means different things for a unit, a resource, and a component, and a robot that tracks only itself conflates them. (c)~A sensor reading records an event without the accountability of a documented check, so robot records need a defined scope and a way to contest them~\cite{Elish2019Crumple}; in hospitals, that accountability comes from regulatory audit. (d)~Evaluation should compare how robotic and non-robotic alternatives distribute work across roles, in addition to task completion.

\subsection{Actions require defined contributions}
\label{disc:actions}
Self-movement requires a new allocation of the checks and recording that accompany human collection (\S\ref{circulation}). Compare departure with an attending worker to departure supported by prior checks or remote assistance: both require an account of equipment, closure, expiration, and the checkout entry. Mandatory attendance everywhere could remove useful flexibility; removing it without supporting its other functions could leave work undone.

The cart is also the artifact being prepared. Staff must be able to hold it stationary while removing trays, cleaning surfaces, checking contents, and installing replacements, so stopping, resuming, redirecting, and manual takeover need to support routine preparation as well as failure recovery. Coactive Design~\cite{Johnson2014Coactive} calls this keeping the robot observable, predictable, and directable to its partners.

A replacement cart can restore unit access while the original is still being prepared, and a tray swap can supply medication without completing work on either cart. After a tray swap, a status the cart reported earlier may no longer describe its contents.

\subsection{Make useful, contestable readiness claims}
\label{disc:claims}
The expiration label is a positive precedent for aggregation: it summarizes separate dates under an explicit rule (\S\ref{accounting}). A robotic cart could likewise provide concise status if its referent and basis are clear. A sensed date, seal, or removal (\S\ref{reserve}), a recorded check, and permission to proceed each establish something different, and a display should keep them distinct for the receiving worker.

For medication removal (\S\ref{sec:clinical-fact}), two alternatives keep inventory and clinical records apart. \emph{Inventory-only support} keeps the event within replenishment and stock work. \emph{Reconciliation support} additionally offers it as a separately identified cue to people completing clinical records, without treating removal as administration. The latter could supply context but also create ambiguous patient associations or more review; evaluation should establish whether it helps people complete the receiving activity.

Confirming a claim requires evidence and ways to defer, correct, or disagree; after the mock code, even which medication had been given was uncertain. Responsibility without corresponding control~\cite{Elish2019Crumple} is a key risk in prospective deployment.

\subsection{Evaluate the distribution of sustaining work}
\label{disc:evaluate}
Autonomous movement is one of several ways to support readiness work. It should be compared with alternatives that need not be robotic: support for restocking (locating stock, which new aides found difficult), for checking (the inspection before a cart departs), and for record retrieval (the electronic log P3 sought, apart from patient charts), as well as request handling (\S\ref{circulation}, \S\ref{accounting}). Evaluation should separate travel and pushing from seeking attendance, locating stock, inspecting, maintaining records, and recovering manually: a shorter journey can coexist with more work at its endpoints. Unit availability, component preparation, and restoration of the removed cart need separate completion conditions (Table~\ref{tab:design}). Benefits should also be assessed by role: P4 located the value of removal tracking in cost savings for the organization.

%% file: tables/design.tex
\begin{table*}[t]
\caption{Prospective robotic-cart inquiry derived from the findings. These design comparisons and evaluation questions have not been validated as requirements.}
\label{tab:design}
\small
\newcommand{\hcell}{\rcell\pretolerance=-1 \hyphenpenalty=1 \finalhyphendemerits=0 }%
\begin{tabular}{@{}p{3.3cm} p{\dimexpr(\textwidth-3.3cm-4\tabcolsep)/2\relax} p{\dimexpr(\textwidth-3.3cm-4\tabcolsep)/2\relax}@{}}
\toprule
\rcell\textbf{Empirical relationship} & \hcell\textbf{Design comparison} & \hcell\textbf{What evaluation should distinguish}\\
\midrule
\rcell Renewal has different triggers (\S\ref{reserve}) & \hcell Respond to expiration, changed markers, and removal with evidence suitable for the worker taking up the request. & \hcell Appropriate attention, unnecessary renewal, and opportunities to correct the interpretation.\\
\addlinespace
\rcell Availability spans bodies, trays, and units (\S\ref{circulation}) & \hcell Compare attended departure with prior checks or assistance; support appropriate component or whole-cart exchange. & \hcell Unit access versus original-cart restoration; travel versus checks, attendance, stock search, and recovery.\\
\addlinespace
\rcell Records connect different claims (\S\ref{accounting}) & \hcell Compare inventory-only sensing with separately identified reconciliation cues; aggregate status only at a defined scope. & \hcell Inventory information versus clinical meaning; useful evidence versus added reviewing and unsupported verification.\\
\bottomrule
\end{tabular}
\end{table*}

%% file: sections/06_limitations.tex
\section{Limitations and Future Work}
\label{sec:limitations}

The study spans two hospitals in one health system, with unequal coverage across settings and roles. We observed no live resuscitation, and no robotic cart was deployed or evaluated; the simulation used a training cart, limiting inference about routine clinical performance. Workload, turnaround, discrepancies, patient outcomes, and employment effects remain unmeasured.

The next step after this pre-robot fieldwork is participatory design and development with clinical and operational staff, including pharmacy, equipment, coordinators, and record reviewers. Comparing the alternatives in Table~\ref{tab:design} as allocations of movement, verification, and recording, staff would help decide which checks change, what counts as evidence, and how a system claim is corrected. Evaluation should then cover ordinary preparation and standby as well as clinical use, compare robotic with non-robotic alternatives by role, and continue into adoption and implementation. Related resources may depend on similar work, but their material requirements and authority arrangements need their own empirical study.

%% file: sections/07_conclusion.tex
\section{Conclusion}
We asked how workers sustain crash-cart readiness beyond bedside use and what roboticists should account for. Readiness work keeps the cart available for its next use: staff renew a reserve before it is consumed, maintain access through separately prepared carts and trays, and connect preparation to records that answer different questions. A robot's task boundary tends to become the boundary of the system built around it; this off-task work crosses that boundary, and a cart that moves, senses, and reports would enter it, not replace it. Roboticists whose systems move or sense shared resources should follow the resource's lifecycle, so the people who sustain it take part in its design; keep unit, resource, and component readiness distinct; scope robot records and make them contestable; and compare how alternatives distribute work across roles.